\documentclass[twocolumn,epjc3]{svjour3}
\journalname{Eur. Phys. J. C}
\usepackage{amsmath,amssymb}
\usepackage{graphicx}
\usepackage{xcolor}
\usepackage{url}
\usepackage{slashed}
\usepackage{booktabs}
\usepackage{microtype}
\usepackage[numbers,sort&compress]{natbib}
\usepackage[colorlinks=true,allcolors=linkblue]{hyperref}   % load last
\definecolor{linkblue}{rgb}{0.05,0.15,0.50}

\newcommand{\figwidth}{\columnwidth}
\newcommand{\appref}[1]{\ref{#1}}   % svjour3 prints "Appendix A" in \ref
\newcommand{\makefrontmatter}{%
  \author{\paperauthor\thanksref{e1,addr1}}%
  \thankstext{e1}{e-mail: \paperemail}%
  \institute{\paperaffil\label{addr1}}%
  \date{}%
  \maketitle
  \begin{abstract}\abstracttext\end{abstract}}
\newcommand{\paperbibliography}[1]{\bibliographystyle{spphys}\bibliography{#1}}

\newcommand{\uu}{\ensuremath{u\bar u}}
\newcommand{\ssb}{\ensuremath{s\bar s}}
\newcommand{\GeV}{\ensuremath{\,\mathrm{GeV}}}
\newcommand{\MeV}{\ensuremath{\,\mathrm{MeV}}}
\newcommand{\figorplaceholder}[3][\figwidth]{%
  \IfFileExists{#2}{\includegraphics[width=#1]{#2}}%
  {\fbox{\parbox[c][4.2cm][c]{0.92\columnwidth}{\centering\small\textbf{Figure placeholder}\\[0.3em]#3}}}}

\begin{document}

\title{Spin--orbit fingerprints of emergent hadron mass in light mesons}

\newcommand{\paperauthor}{Z.-N. Xu}
\newcommand{\paperemail}{zhenni.xu@dci.uhu.es}
\newcommand{\paperaffil}{Dpto.\ Ciencias Integradas, Centro de Estudios Avanzados en Fis., Mat.\ y Comp., \\
\hspace*{0.5em}Fac.~Ciencias Experimentales, \href{https://ror.org/03a1kt624}{Universidad de Huelva}, E-21071 Huelva, Spain}

\newcommand{\abstracttext}{%
Dynamical chiral symmetry breaking generates both a running quark mass and a dressed-quark
anomalous chromomagnetic moment (ACM). The ACM is thus an expression of emergent hadron mass. We
test whether its effects on light mesons with $J\leq 3$ follow the pattern expected from a
spin--orbit interaction. We compare a symmetry-preserving Bethe--Salpeter kernel that includes the
ACM with standard rainbow--ladder (RL) truncation and with a no-ACM calculation matched in
interaction width and dressed-quark mass at zero momentum. Relative to the matched calculation, the
full kernel raises the ${}^3P_0$ scalar mass most, followed by the ${}^3P_1$ and ${}^1P_1$
axial-vector masses. The splitting $M({}^3P_1)-M({}^1P_1)$ increases by about $44\MeV$ in both the
$u\bar u$ and $s\bar s$ sectors. In the stretched
($J=L+1$) ${}^3P_2$ channel, the eigenvalues indicate increased attraction. This pattern is
consistent with a spin--orbit interaction, although the relative mass shifts differ from those of a
pure $\mathbf{L}\cdot\mathbf{S}$ term. In a rest-frame decomposition, the ACM also turns the $u\bar u$
and $s\bar s$ scalar cores from mixed $S$- and $P$-wave states into predominantly $P$-wave ones. At $J=3$, it lifts the
near-degeneracy between pairs of opposite-parity $s\bar s$ eigenvalue curves related by a $\gamma_5$
mapping. Compared with RL, the full kernel brings the $a_1$--$\rho$ splitting close to experiment and
moves the ${}^1D_2$ pseudotensor masses to within about 6\% of experiment. The stretched ${}^3P_2$ and
${}^3D_3$ states remain 14--16\% too light and therefore constrain the spin dependence of the
interaction beyond the axial-vector sector.}

\makefrontmatter

%% ----------------------------------------------------------------------------
\section{Introduction}
\label{sec:intro}

The light-meson spectrum bears directly on how the bulk of hadron mass emerges in QCD despite the
small current masses of the light quarks \cite{Roberts:2021nhw,Ding:2022ows,Ferreira:2023fva}. Its most conspicuous features reflect dynamical
chiral symmetry breaking (DCSB): the pion is exceptionally light, whereas the $\rho$ is not,
and the $a_1(1260)$ and $\rho(770)$ are separated by about $455\MeV$. How these effects evolve
with spin and excitation remains less clear. High-statistics experiments have mapped the
light-meson spectrum, including states with $J\ge3$ \cite{Ketzer:2019wmd}, while searches for
hybrid and exotic mesons continue \cite{Meyer:2015eta,ParticleDataGroup:2024cfk}. The observed
$a_1$, $b_1$ and $a_2$ states, conventionally assigned to $P$-wave multiplets, lie within
$90\MeV$ of each other. By contrast, the opposite-parity states $\pi_2(1670)$ and $a_2(1320)$
are separated by about $350\MeV$. In this work we relate these patterns, and the
proposed effective restoration of chiral symmetry at high excitation \cite{Glozman:2002kq,Glozman:2007ek},
to the spin dependence of the quark--gluon interaction and hence to the mechanisms of emergent hadron
mass (EHM).

Continuum Schwinger-function methods, based on the Dyson--Schwinger equations (DSEs) for the
dressed-quark propagator and the Bethe--Salpeter equation (BSE) for meson bound states, provide
a Poincar\'e-covariant and symmetry-preserving framework for hadron spectroscopy and structure
\cite{Eichmann:2016yit,Sanchis-Alepuz:2011egq,Roberts:2021nhw,Yao:2026phv,Eichmann:2025wgs,Yao:2025xjx,Xu:2026mds,Ye:2026zkw,Hu:2026ecj}. In its simplest
symmetry-preserving truncation, the rainbow--ladder (RL) approximation, this framework
successfully describes ground-state pseudoscalar and vector mesons
\cite{Maris:1999nt,Qin:2011dd,Xu:2024fun,Yao:2021pyf,Xu:2025hjf}. Its accuracy is,
however, strongly channel dependent, with significant discrepancies in scalar and axial-vector
ground states, radial excitations and exotic channels
\cite{Krassnigg:2009zh,Fischer:2014xha,Qin:2011dd,Hagel:2025ngi,Eichmann:2016hgl}. In particular, the
masses of the axial-vector mesons $a_1$ and $b_1$, identified in the quark model as $^3P_1$
and $^1P_1$ states, are substantially underestimated in RL. The resulting $a_1$--$\rho$ splitting,
which is sensitive to DCSB, is consequently too small \cite{Chang:2011ei}.

Going beyond RL while preserving the relevant Ward--Green--Takahashi identities requires
a bound-state kernel constructed consistently with the dressed quark--gluon vertex
\cite{Chang:2009zb}; this can be done with a vertex ansatz, as here, or with a vertex obtained from
its own Dyson--Schwinger equation \cite{Williams:2015cvx,Ferreira:2026gbe,Hagel:2026jen}. The dressed vertex carries a
large dressed-quark anomalous
chromomagnetic moment (ACM), which is generated dynamically together with the running quark mass
and is therefore itself an expression of EHM \cite{Chang:2010hb,Roberts:2021nhw}. Its spin
structure produces effects that, in quantum mechanics, would be ascribed to spin--orbit
interactions, and has been shown to lift the axial-vector masses towards their empirical
values \cite{Chang:2011ei}. A kernel of this type, which we refer to as EHM-improved, also
describes the first radial excitations of $u$, $d$, $s$ mesons: it corrects level orderings that RL
inverts, such as $m_{\rho'}<m_{\pi'}$, and reduces the mean deviation of the ground-state and
first-radial-excitation masses from experiment from 13\% in RL to 3\% \cite{Xu:2022kng}. Its effect
is not limited to masses: for the radially excited pion, RL does not ensure a positive valence
distribution function, whereas the EHM-improved kernel yields a sound structural picture and a mass
consistent with experiment \cite{Xu:2025cyj}. Here we use this kernel to study light mesons with
$J\le3$ in the $\uu$, $\ssb$ and $u\bar s$ sectors.

Masses do not show how the kernel changes the internal structure of a bound state. To examine it, we
decompose the Bethe--Salpeter wave function into rest-frame orbital-angular-momentum (OAM)
components \cite{Hilger:2015ora,Xiao:2025cqz,Cheng:2025sdp,Zeng:2026peb}; quark OAM in hadron wave
functions has been of interest since the proton spin puzzle \cite{Cheng:2023kmt}. OAM is not Poincar\'e invariant,
and the partition of the normalisation into partial waves is not unique \cite{Xiao:2025cqz}. Within a
fixed scheme, however, the decomposition can still be used to compare truncations. Since the EHM-improved kernel depends on
the total momentum, we employ a Nakanishi-type normalisation \cite{Nakanishi:1965zza}, which
avoids the explicit differentiation of the kernel required in the usual canonical
normalisation formula.

Earlier work established the importance of the vertex for low-lying meson masses
\cite{Chang:2011ei,Xu:2022kng}. Here we ask whether it affects all $P$-wave channels alike. This is a
sharper test of the spin--orbit picture than the axial-vector masses alone: $\langle\mathbf{L}\cdot\mathbf{S}\rangle$
is negative for the $^3P_0$ and $^3P_1$ states but positive for the stretched $^3P_2$, so an
interaction that raises the former should lower the latter.
To separate the ACM from the change in interaction width, we compare the full EHM-improved kernel
with a no-ACM control matched in $\omega$ and $M_f(0)$; this distinguishes the response of the
scalar core from the relative shift of the two axial-vector states, and shows that the ACM does act in the
opposite direction on the stretched $^3P_2$ states. The orbital analysis, applied to all three
calculations, shows that the ACM is also responsible for the largest change in the wave functions:
the scalar core becomes predominantly $P$ wave. The
high-spin channels show where the same interaction stops giving an accurate spectrum.

After summarising the framework in Sect.~\ref{sec:framework}, we present the spectrum and
discuss the pattern of chiral-symmetry breaking for the higher-spin states in
Sect.~\ref{sec:spectrum}. The OAM decomposition is analysed in Sect.~\ref{sec:oam}, and
Sect.~\ref{sec:summary} concludes. {Numerical details, including the continuation used for states beyond the directly accessible mass range, are given in \appref{app:numerics}, while the orbital decompositions are presented in \appref{app:oamvalidation}}.

%% ----------------------------------------------------------------------------
\section{Framework}
\label{sec:framework}

\subsection{Gap and Bethe--Salpeter equations}

The dressed-quark propagator of flavour $f$, $S_f(p)^{-1}=i\gamma\cdot p\,A_f(p^2)+B_f(p^2)$,
with mass function $M_f(p^2)=B_f(p^2)/A_f(p^2)$, solves
\begin{align}
 S_f^{-1}(p)={}&Z_2\,(i\gamma\cdot p+m_f)+Z_1\int_q^\Lambda g^2 D_{\mu\nu}(p-q)\nonumber\\
 &\times\tfrac{\lambda^a}{2}\gamma_\mu S_f(q)\tfrac{\lambda^a}{2}\Gamma_\nu(q,p),
 \label{eq:gap}
\end{align}
renormalised at $\zeta=19\GeV$. A meson of total momentum $P$ ($P^2=-M^2$) built from flavours
$f,g$ is described by the Bethe--Salpeter amplitude $\Gamma(k;P)$, obtained from the eigenvalue
problem
\begin{align}
 \lambda(P^2)\,\Gamma(k;P)&=\int_q^\Lambda K(k,q;P)\,\chi(q;P),\label{eq:bse}\\
 \chi(q;P)&=S_f(q_+)\,\Gamma(q;P)\,S_g(q_-),\nonumber
\end{align}
with $q_+=q+\eta P$, $q_-=q-(1-\eta)P$. A bound state corresponds to $\lambda(-M^2)=1$; $\chi$ is
the Bethe--Salpeter wave function.

\begin{table}[t]
\centering
\caption{Interaction parameters (masses at $\zeta=19\GeV$)
and dressed-quark masses at $p^2=0$.
The parabola bounding the domain of $S_f$ has apex
$-\Delta_f^2$ (\appref{app:numerics}).
$D$ is in $\mathrm{GeV}^2$, $\eta_\kappa$ is dimensionless,
and all other entries are in GeV.}
\label{tab:params}
\begin{tabular}{@{}lcc@{}}
\toprule
Parameter & RL & EHM-improved \\
\midrule
$\omega$     & 0.5    & 0.8    \\
$D$          & 1.024  & 0.45   \\
$\eta_\kappa$ & 0      & 1.2    \\
$m_u$        & 0.0034 & 0.0016 \\
$m_s$        & 0.082  & 0.0536 \\
$M_u(0)$     & 0.509  & 0.460  \\
$M_s(0)$     & 0.695  & 0.544  \\
$\Delta_u$   & 0.50   & 0.62   \\
$\Delta_s$   & 0.70   & 0.72   \\
\bottomrule
\end{tabular}
\end{table}

\paragraph{RL baseline.}
In RL truncation,
\begin{equation}
 Z_1g^2D_{\mu\nu}(k)\Gamma_\nu\to k^2\mathcal{G}(k^2)D^{\rm free}_{\mu\nu}(k)\gamma_\nu ,
\end{equation}
and $K$ is the corresponding ladder kernel. We use the Qin--Chang (QC) interaction
\cite{Qin:2011dd},
\begin{equation}
 \mathcal{G}(s)=\frac{8\pi^2}{\omega^4}De^{-s/\omega^2}
 +\frac{8\pi^2\gamma_m\,\mathcal{F}(s)}{\ln\!\left[\tau+(1+s/\Lambda_{\rm QCD}^2)^2\right]},
 \label{eq:qc}
\end{equation}
with $\gamma_m=12/25$, $\Lambda_{\rm QCD}=0.234\GeV$, $\tau=e^2-1$,
$\mathcal{F}(s)=[1-\exp(-s/4m_t^2)]/s$, $m_t=0.5\GeV$, and the standard parameters
$\omega=0.5\GeV$, $D\omega=(0.8\GeV)^3$, $m_{u}=3.4\MeV$, $m_s=82\MeV$ of Ref.~\cite{Qin:2011dd}.
No parameter is adjusted. Ground-state pseudoscalar and vector observables are insensitive to
$\omega\in[0.4,0.6]\GeV$ at fixed $D\omega$ \cite{Qin:2011dd,Yao:2024ixu}.%
\footnote{We have checked that RL with $\omega=0.8\GeV$ (the value used in the EHM-improved kernel) and $D$
retuned to $m_\pi$ and $f_\pi$ gives $m_{b_1}>m_{a_1}$, at variance with the standard RL ordering;
RL at such large $\omega$ is outside the domain where it has been validated, which is why the
standard parameters are used as baseline.}

\begin{figure}[!t]
\centering
\figorplaceholder{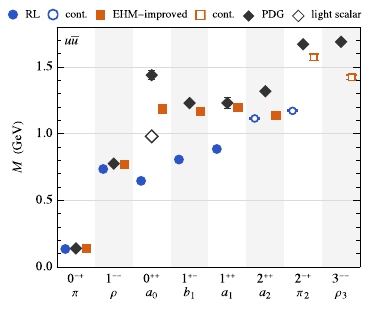}{Spectrum of the $\uu$ mesons.}
\caption{Masses of the $\uu$ mesons: RL (circles) and EHM-improved kernel (squares), compared with the PDG
values (diamonds with the PDG mass uncertainties; open diamond: light scalar candidate $a_0(980)$). Open
symbols with error bars are obtained by continuation; the error bars combine both uncertainties of
Table~\ref{tab:masses} and, for the RL states, are comparable to the symbol size. Values from
Tables~\ref{tab:psv} and \ref{tab:masses}.}
\label{fig:spec_uu}
\end{figure}

\paragraph{EHM-improved kernel.}
We employ the symmetry-preserving kernel construction of
Refs.~\cite{Qin:2020jig,Xu:2022kng}, which relates the
Bethe--Salpeter kernel to the dressed quark--gluon vertex
through the vector and axial-vector Ward--Green--Takahashi
identities \cite{Chang:2009zb}.
Writing $\ell=k-q$, the vertex is
\begin{align}
 \Gamma_\nu(q,k)
 &=\gamma_\nu+\tau_\nu(\ell), \\
 \tau_\nu(\ell)
 &=\sigma_{\ell\nu}\,\kappa(\ell^2),
 \qquad
 \kappa(\ell^2)
 =\frac{\eta_\kappa}{\omega}
   \exp\!\left(-\frac{\ell^2}{\omega^2}\right),
 \label{eq:acm-vertex}
\end{align}
where
$\sigma_{\ell\nu}=\ell_\mu\sigma_{\mu\nu}$ and
$\sigma_{\mu\nu}=\tfrac{i}{2}[\gamma_\mu,\gamma_\nu]$.
Any common dressing of the vertex is absorbed into the
effective interaction $\mathcal{G}$ in Eq.~\eqref{eq:qc}.
For compactness, we define the colour-singlet interaction
\begin{equation}
 \begin{aligned}
 \mathcal{D}_{\mu\nu}(\ell)
 &=C_F\,\mathcal{G}(\ell^2)T_{\mu\nu}(\ell),
 \qquad
 C_F=\frac{4}{3},\\
 T_{\mu\nu}(\ell)
 &=\delta_{\mu\nu}-\frac{\ell_\mu\ell_\nu}{\ell^2}.
 \end{aligned}
\end{equation}
The corresponding two-body kernel is
\begin{align}
 K(k,q;P)
 ={}&
 -\mathcal{D}_{\mu\nu}(\ell)
       \gamma_\mu\otimes\gamma_\nu
 -\mathcal{D}_{\mu\nu}(\ell)
       \gamma_\mu\otimes\tau_\nu(\ell)
 \nonumber\\
 &+\mathcal{D}_{\mu\nu}(\ell)
       \tau_\nu(\ell)\otimes\gamma_\mu
 +K_{\rm ad}(k,q;P),
 \label{eq:ehm-kernel}
\end{align}
with
\begin{align}
 K_{\rm ad}
 ={}&
 [\mathbf{1}\otimes_+\mathbf{1}]\,f_{p0}
 -\mathcal{D}_{\mu\nu}(\ell)
   [\gamma_\mu\otimes_+\gamma_\nu]\,f_{p1}
 \nonumber\\
 &+[\mathbf{1}\otimes_-\mathbf{1}]\,f_{n0}
 -\mathcal{D}_{\mu\nu}(\ell)
   [\sigma_{\ell\mu}\otimes_-\sigma_{\ell\nu}]\,f_{n1}.
 \label{eq:ehm-kernel-additional}
\end{align}
Here $f_{pj}=f_{pj}(\ell^2;P^2)$ and
$f_{nj}=f_{nj}(\ell^2;P^2)$, with $j=0,1$.
The tensor products act on a Dirac matrix $X$ according to
\begin{equation}
 \begin{aligned}
 (A\otimes B)X&=AXB,\\
 (A\otimes_\pm B)X
 &=\frac{1}{2}A\bigl(X\pm\gamma_5X\gamma_5\bigr)B.
 \end{aligned}
\end{equation}

\begin{figure}[!t]
\centering
\figorplaceholder{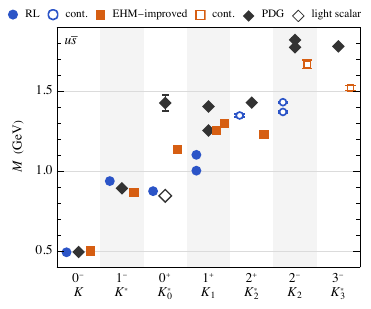}{Spectrum of the $u\bar s$ mesons.}
\caption{As Fig.~\ref{fig:spec_uu}, for the $u\bar s$ mesons (open diamond: $K_0^*(700)$). For the $1^+$
channel both computed states and both $K_1$ mesons are shown, for the $2^-$ channel two RL states and
both $K_2(1770)$ and $K_2(1820)$.}
\label{fig:spec_us}
\end{figure}

The auxiliary functions $f_{pj}$ and $f_{nj}$ are not free parameters: they follow from the vector and
axial-vector Ward--Green--Takahashi identities through linear integral equations that involve the Dirac-vector and
Dirac-scalar parts of the quark propagators \cite{Qin:2020jig,Xu:2022kng}. Four real functions are
required for equal flavours and six for unequal flavours; for $\eta_\kappa=0$ they vanish and the RL
kernel is recovered. They are solved numerically anew at each value of $P^2$ used to construct the eigenvalue curve (\appref{app:numerics}).

The ACM strength is not fixed by first-principles input; previous applications have employed
$\eta_\kappa=1.1$--$1.2$ \cite{Aguilar:2023mam,Xu:2022kng,Xiao:2025cqz,Aguilar:2024ciu}. We use $\eta_\kappa=1.2$, following
Ref.~\cite{Xu:2022kng},\footnote{With the parameter set of Ref.~\cite{Xiao:2025cqz}, $\eta_\kappa=1.1$, the
meson masses change only slightly.} and $\omega=0.8\GeV$. With these quantities fixed, the interaction
strength $D$ and the current-quark masses $m_u,m_s$ are calibrated jointly to the ground-state masses
$m_\rho,m_\pi,m_K$ (Table~\ref{tab:params}). No additional parameters are adjusted to the scalar,
axial-vector or higher-spin states.

The propagators are computed on parabolic domains in the complex plane, whose size is limited by the
complex-conjugate singularities of the dressed-quark propagator\,\cite{Li:2026ulg}; the BSE can therefore be solved directly
only for $M<\Delta_f+\Delta_g$ (Table~\ref{tab:params}), and heavier states are obtained by continuing the
eigenvalue curve (\appref{app:numerics}). States with definite charge-conjugation parity are
identified from the symmetry of the Bethe--Salpeter amplitudes under $k\to-k$.

\begin{figure}[!t]
\centering
\figorplaceholder{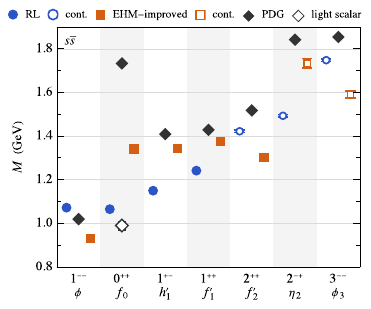}{Spectrum of the $\ssb$ mesons.}
\caption{As Fig.~\ref{fig:spec_uu}, for the $\ssb$ mesons (open diamond: $f_0(980)$).}
\label{fig:spec_ss}
\end{figure}

%% ----------------------------------------------------------------------------
\section{Spectrum}
\label{sec:spectrum}

\begin{table}[!t]
\centering
\caption{Pseudoscalar and vector mesons (GeV). Decay constants in the convention $f_\pi\approx0.092\GeV$;
the experimental vector decay constants follow from $\Gamma(V\to e^+e^-)$ for the $\rho$ and $\phi$ and from
$\mathcal{B}(\tau^-\to K^{*-}\nu_\tau)$ for the $K^*$ \cite{ParticleDataGroup:2024cfk}.
Entries marked with $\dagger$ were used to fix the parameters (for RL in Ref.~\cite{Qin:2011dd});
they are not predictions. Pseudoscalar observables are
evaluated at the calibration points $M=0.140$ and $0.494\GeV$. The sensitivity to the
auxiliary functions is discussed in \appref{app:numerics}.}
\label{tab:psv}
\begin{tabular}{lccc}
\toprule
 & RL & EHM-improved & expt.~\cite{ParticleDataGroup:2024cfk}\\
\midrule
$m_\pi$ & 0.135\rlap{$^\dagger$} & 0.14\rlap{$^\dagger$} & 0.140\\
$f_\pi$ & 0.093 & 0.098 & 0.092\\
$m_K$   & 0.492\rlap{$^\dagger$} & 0.50\rlap{$^\dagger$} & 0.494\\
$f_K$   & 0.110 & 0.112 & 0.110\\
\midrule
$m_\rho$ & 0.735 & 0.770\rlap{$^\dagger$} & 0.775\\
$f_\rho$ & 0.147 & 0.162 & 0.155\\
$m_{K^*}$ & 0.937 & 0.867 & 0.892\\
$f_{K^*}$ & 0.177 & 0.166 & 0.145\\
$m_\phi$ & 1.072 & 0.931 & 1.019\\
$f_\phi$ & 0.185 & 0.177 & 0.161\\
\bottomrule
\end{tabular}
\end{table}

\begin{table*}[t]
\centering
\caption{Masses (GeV) of scalar, axial-vector, tensor, pseudotensor and spin-three mesons. Entries with
uncertainties are obtained by continuation of the eigenvalue curve (\appref{app:numerics}), except the
EHM-improved $\ssb$ scalar, which requires local interpolation. For continued states the first
uncertainty combines the window dependence with the continuation systematic; the second, given for the
EHM-improved kernel only, reflects the numerical uncertainty of the auxiliary functions. A dash: not
determined (see text). The $2^{--}$ channels are not listed: the RL states were not computed and the
EHM-improved ones cannot be determined reliably. For the scalars, the light and the heavier experimental
candidates are listed; the computed states are quark--antiquark cores (see text). RL results with the MT
interaction for further $J\le5$ states are given in Refs.~\cite{Fischer:2014xha,Hagel:2025ngi}, with the
QC interaction for $J\le2$ in Ref.~\cite{Hagel:2025ngi}; exploratory beyond-RL masses for selected
states with $J\le4$ are given in Ref.~\cite{Hagel:2026jen}. Experimental values from
Ref.~\cite{ParticleDataGroup:2024cfk}, with asymmetric uncertainties symmetrised; for the scalars Breit--Wigner masses are given where the PDG also
quotes a pole position. The assignment of the $\eta_2(1870)$ to the $\ssb$ $2^{-+}$ is tentative.
The two $u\bar s$ $1^+$ states are eigenstates of the full equation, in which the $^3P_1$ and $^1P_1$
configurations mix; they are compared with the physical $K_1$ mesons in order of mass.}
\label{tab:masses}
\begin{tabular}{llcccl}
\toprule
$J^{PC}$ & system & RL & EHM-improved & expt. & state\\
\midrule
$0^{++}$ & $\uu$     & 0.646 & 1.184     & 0.980(20)/1.439(34) & $a_0(980)/a_0(1450)$\\
$0^{+}$  & $u\bar s$ & 0.874 & 1.133     & 0.845(17)/1.425(50) & $K_0^*(700)/K_0^*(1430)$\\
$0^{++}$ & $\ssb$    & 1.065 & 1.341(10) & 0.990(20)/1.733(8)  & $f_0(980)/f_0(1710)$\\
\midrule
$1^{++}$ & $\uu$  & 0.885 & 1.197 & 1.230(40) & $a_1(1260)$\\
$1^{+-}$ & $\uu$  & 0.806 & 1.167 & 1.230(3)  & $b_1(1235)$\\
$1^{+}$  & $u\bar s$ & 1.002 & 1.251 & 1.253(7) & $K_1(1270)$\\
$1^{+}$  & $u\bar s$ & 1.101 & 1.298 & 1.403(7) & $K_1(1400)$\\
$1^{++}$ & $\ssb$ & 1.242 & 1.374 & 1.428(1)  & $f_1(1420)$\\
$1^{+-}$ & $\ssb$ & 1.150 & 1.342 & 1.409(9)  & $h_1(1415)$\\
\midrule
$2^{++}$ & $\uu$     & 1.114(5) & 1.138 & 1.318(1) & $a_2(1320)$\\
$2^{+}$  & $u\bar s$ & 1.347(9) & 1.227 & 1.427(2) & $K_2^*(1430)$\\
$2^{++}$ & $\ssb$    & 1.422(5) & 1.303 & 1.517(3) & $f_2'(1525)$\\
\midrule
$2^{-+}$ & $\uu$     & 1.171(5) & 1.573(21)(15) & 1.671(3)  & $\pi_2(1670)$\\
$2^{-}$  & $u\bar s$ & 1.369(5) & 1.667(22)(15) & 1.773(8)  & $K_2(1770)$\\
$2^{-}$  & $u\bar s$ & 1.430(5) & --            & 1.819(12) & $K_2(1820)$\\
$2^{-+}$ & $\ssb$    & 1.493(5) & 1.734(16)(15) & 1.842(8)  & $\eta_2(1870)$\\
\midrule
$3^{--}$ & $\uu$     & --       & 1.423(5)(15) & 1.689(2) & $\rho_3(1690)$\\
$3^{-}$  & $u\bar s$ & --       & 1.519(5)(15) & 1.779(8) & $K_3^*(1780)$\\
$3^{--}$ & $\ssb$    & 1.748(6) & 1.591(6)(15) & 1.854(7) & $\phi_3(1850)$\\
\bottomrule
\end{tabular}
\end{table*}

\subsection{Pseudoscalar and vector mesons}
\label{sec:psv}

Figures~\ref{fig:spec_uu}--\ref{fig:spec_ss} compare the computed spectrum with experiment, and
Table~\ref{tab:psv} lists the pseudoscalar and vector mesons. The RL results agree with those of
Refs.~\cite{Qin:2011dd,Hagel:2025ngi}. With the EHM-improved kernel the pion and kaon masses are
calibration inputs, reproduced within the uncertainty of the auxiliary functions, to which these
states are sensitive because their eigenvalue curves are very flat.

The $K^*$ and $\phi$ lie above experiment in RL and below it with the EHM-improved kernel. A comparison
across channels shows why. With the EHM-improved kernel the $\ssb$--$\uu$ mass difference is nearly the
same in all channels, about $170\MeV$, close to $2[M_s(0)-M_u(0)]$ (Table~\ref{tab:params}), as for a
constituent-quark mass difference. Experimentally it decreases with orbital excitation, from $244\MeV$
for $\phi$--$\rho$ to 165--$200\MeV$ for the $P$- and $D$-wave states, as in potential models
\cite{Godfrey:1985xj}. The kernel therefore describes the excited states but not the $\phi$, whose low
mass reflects a missing quark-mass dependence of the orbital excitation energies rather than only the
calibration of $m_s$. In RL, with its heavier strange quark, the difference is about twice as large.

\subsection{Axial-vector mesons}
\label{sec:axial}

The $a_1$--$\rho$ splitting is a direct measure of DCSB in the spectrum. In RL it is only about a
third of the empirical value; with the EHM-improved kernel it comes close to experiment
(Tables~\ref{tab:psv} and \ref{tab:masses}), even though the infrared dressed-quark mass is smaller
than in RL (Fig.~\ref{fig:massfunction}). At the same time the $a_1$ and $b_1$ move closer together.
Experimentally the two are degenerate within errors \cite{ParticleDataGroup:2024cfk}, so the data favour
a small splitting but do not fix its sign. The RL pattern agrees with earlier calculations
\cite{Hagel:2025ngi,Fischer:2014xha}, and the larger vector--axial-vector splitting accords with results
from self-consistently dressed vertices \cite{Williams:2015cvx,Ferreira:2026gbe}.

Standard RL and the EHM-improved kernel differ in interaction width as well as in vertex structure. To
isolate the ACM we use a third calculation with the width and current-quark masses of the EHM-improved
set but $\eta_\kappa=0$. Its strength $D$ is chosen separately for $u$ and $s$ quarks so that $M_f(0)$
agrees with the EHM-improved value (Table~\ref{tab:params}); for $p<1\GeV$ the two mass functions then
differ by less than $0.02\GeV$. Differences between the full kernel and
this control therefore measure the effect of the ACM.

Relative to the control, the ACM raises both axial-vector states, the $1^{++}$ more than the $1^{+-}$
(Table~\ref{tab:control}). The shifts are smaller for strange quarks, but their difference is almost
the same for both flavours, about $44\MeV$. In the control, as in RL with $\omega=0.8\GeV$
(Sect.~\ref{sec:framework}), the $1^{+-}$ lies slightly above the $1^{++}$; the ACM shift places the
$1^{++}$ above it. A
flavour-independent splitting of this kind is what one expects from a spin-dependent contribution of
the vertex \cite{Chang:2011ei}. The step from RL to the control changes the width, the interaction
strength and the current-quark masses at once, so its mass shifts have no simple interpretation.

In the $u\bar s$ sector $C$ is not a good quantum number, and the two $1^+$ states mix the $^3P_1$
and $^1P_1$ configurations. With the EHM-improved kernel the lower state agrees with the $K_1(1270)$,
whereas the upper one lies 7\% below the $K_1(1400)$. Their splitting is about $50\MeV$, only slightly larger than the $30\MeV$ between $a_1$ and $b_1$, instead of the empirical $150\MeV$, so the mixing that pushes the physical states apart is too weak. Mixing requires the quark and antiquark to differ, and the EHM-improved
propagators have a smaller difference $M_s(0)-M_u(0)$ than RL (Table~\ref{tab:params}). No control
was computed for $u\bar s$, so we cannot say how much of this is due to the ACM itself.

\subsection{Scalar mesons}
\label{sec:scalar}

In RL the $\uu$ scalar lies below the $\rho$, as in Ref.~\cite{Qin:2011dd}. The EHM-improved kernel
moves the scalar cores up by several hundred MeV in all three flavour sectors (Table~\ref{tab:masses}),
and the matched control attributes this rise to the ACM (Table~\ref{tab:control}). For both $\uu$ and
$\ssb$ the ACM shift is largest for the $^3P_0$ state, smaller for the $^3P_1$ and smallest for the
$^1P_1$. This is the ordering of a spin--orbit interaction, with $\langle\mathbf{L}\cdot\mathbf{S}\rangle
=-2$, $-1$ and $0$, acting with the sign that raises states of negative $\langle\mathbf{L}\cdot\mathbf{S}\rangle$.
The proportions differ, however. A pure $\mathbf{L}\cdot\mathbf{S}$ term on top of a common shift would
make the excess of the $^3P_0$ over the $^1P_1$ twice that of the $^3P_1$, whereas we find a ratio of
7--9, so the analogy is qualitative. For $\ssb$ the step from RL to the control lowers the scalar mass
and partly offsets the ACM. The accompanying changes in orbital
composition are examined in Sect.~\ref{sec:oam}.

The lightest experimental scalars, $f_0(500)$, $K_0^*(700)$, $a_0(980)$ and $f_0(980)$, are not expected to be
predominantly quark--antiquark states: they couple strongly to meson--meson channels, absent from both
truncations, and have been described as tetraquarks or meson--meson molecules
\cite{Pelaez:2015qba,Heupel:2012ua,Eichmann:2015cra,Santowsky:2020pwd,Eichmann:2016yit}. The computed
masses should therefore be interpreted as those of quark--antiquark cores \cite{Chen:2012qr,Xu:2022kng},
which mix with these components to form the physical states. With the EHM-improved kernel they lie
between the light scalars and the heavier $a_0(1450)$, $K_0^*(1430)$ and $f_0(1710)$. Calculations with
a vertex obtained from its Dyson--Schwinger equation disagree in this channel: the 3PI calculation of
Ref.~\cite{Williams:2015cvx} lifts the lightest quark--antiquark scalar to $1.1(1)\GeV$, close to the
cores found here, whereas an exploratory 3PI kernel-first calculation finds the lightest $\uu$ core
near $0.5\GeV$, below its RL value \cite{Hagel:2026jen}. The scalar core is therefore a sensitive
discriminator between treatments of the vertex.
Coupling to these channels is expected to lower the core masses, particularly for the scalars, which
couple to pairs of pseudoscalar mesons in an $S$ wave: in a 4PI calculation the $P$-wave $\pi\pi$
channel alone lowers the $\rho$ by about $150\MeV$ \cite{Wessely:2026cqq}.

\subsection{Tensor and pseudotensor mesons}
\label{sec:tensor}

\begin{table}[tbp]
\centering\small
\caption{Equal-flavour scalar and axial-vector masses (GeV) in standard RL, in the matched no-ACM control
and with the full EHM-improved kernel. Both the control and the full kernel use
$\omega=0.8\GeV$ and the same current-quark masses, $m_u=1.6\MeV$ and $m_s=53.6\MeV$
at $\zeta=19\GeV$. To match $M_f(0)$ at $\eta_\kappa=0$, the control uses $D=1.32\,\mathrm{GeV}^2$ for $u$ and
$1.04\,\mathrm{GeV}^2$ for $s$. All entries lie within their respective direct domains.
The no-ACM masses are obtained by interpolating to the crossing $\lambda(M)=1$;
the full-kernel $\ssb$ scalar also requires local interpolation
(\appref{app:numerics}). For the no-ACM control, varying the interpolation window or polynomial degree
changes the extracted masses by less than $1\MeV$ in the axial-vector channels
and by up to $5\MeV$ in the scalar channels.
The last two columns give the successive mass differences in MeV:
$\delta_{\rm match}=M_{\rm control}-M_{\rm RL}$ and
$\delta_{\rm ACM}=M_{\rm full}-M_{\rm control}$, computed from the unrounded masses.
The first includes all changes needed to reach the matched no-ACM interaction. No control masses are
given for the $2^{++}$ states, whose no-ACM eigenvalues remain below 0.5 within the direct domains
(Sect.~\ref{sec:tensor}).}
\label{tab:control}
\setlength{\tabcolsep}{4pt}
\begin{tabular}{@{}lccccc@{}}
\toprule
State & RL & no-ACM & full & $\delta_{\rm match}$ & $\delta_{\rm ACM}$ \\
\midrule
$a_0$ ($\uu$, $0^{++}$)   & 0.646 & 0.666 & 1.184     & $+20$  & $+518$ \\
$a_1$ ($\uu$, $1^{++}$)   & 0.885 & 1.042 & 1.197     & $+157$ & $+156$ \\
$b_1$ ($\uu$, $1^{+-}$)   & 0.806 & 1.055 & 1.167     & $+249$ & $+112$ \\
$f_0$ ($\ssb$, $0^{++}$)  & 1.065 & 0.961 & 1.341(10) & $-104$ & $+380$ \\
$f'_1$ ($\ssb$, $1^{++}$) & 1.242 & 1.257 & 1.374     & $+15$  & $+117$ \\
$h'_1$ ($\ssb$, $1^{+-}$) & 1.150 & 1.269 & 1.342     & $+119$ & $+73$ \\
\bottomrule
\end{tabular}
\end{table}

With the EHM-improved kernel the $2^{++}$ ground states are directly accessible, whereas the
pseudotensors and all RL $J=2$ states are obtained by continuation (\appref{app:continuation}); the
$2^{--}$ states and the upper $u\bar s$ $2^-$ cannot be determined reliably. The two parities respond
differently to the kernel. The $2^{-+}$ states ($^1D_2$) and the lower $u\bar s$ $2^-$ rise
substantially and end up within about 6\% of experiment, an improvement comparable to that for the
axial vectors. The $2^{++}$ mesons ($^3P_2$) barely move and remain about 14\% too light, so that the
$a_2$ now lies below the $a_1$ and $b_1$ instead of about $90\MeV$ above them.

This is the behaviour expected from the spin--orbit-like term found in Sect.~\ref{sec:scalar}. A term
that raises the $^3P_0$ and $^3P_1$ relative to the $^1P_1$ lowers the stretched ($J=L+1$) $^3P_2$
state, for which $\langle\mathbf{L}\cdot\mathbf{S}\rangle=L>0$. The matched control confirms it. At
fixed $M$ the ACM roughly doubles the leading $2^{++}$ eigenvalue near the upper end of the direct
domain, for both $\uu$ and $\ssb$, whereas without the ACM the eigenvalue stays below 0.5 throughout
that domain (\appref{app:continuation}). The ACM therefore lowers the $^3P_2$ while it raises the other
triplet states, although the size of the shift cannot be determined here. The stretched $^3D_3$ states
show the same deficit (Sects.~\ref{sec:j3} and \ref{sec:chiral}). The same 3PI kernel-first
calculation also brings the $\pi_2$ close to experiment, but finds $2^{++}$ masses compatible with
experiment within uncertainties of 80--$130\MeV$ \cite{Hagel:2026jen}. This suggests that the
deficit of the stretched states reflects the form of the ACM in the present kernel rather than the
dressing of the vertex as such.

In RL the pseudotensors are much lighter and lie only slightly above
the $2^{++}$, whereas in nature, and with the EHM-improved kernel, the $2^{-+}$ states lie well above them.
We return to this near degeneracy in Sect.~\ref{sec:chiral}.

\begin{figure}[!t]
\centering
\figorplaceholder{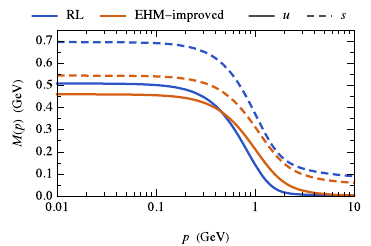}{$M_u(p^2)$ and $M_s(p^2)$ for RL and EHM-improved
(data in \texttt{runs/*/outdata/gapy\_*\_z.txt}).}
\caption{Dressed-quark mass functions $M(p)$ on the real axis for $u$ (solid) and $s$ (dashed) quarks,
in RL with the standard QC interaction (blue) and with the EHM-improved kernel (orange).}
\label{fig:massfunction}
\end{figure}

\subsection{Spin-three mesons}
\label{sec:j3}

The $3^{--}$ ground states, $^3D_3$ in the quark model, are obtained by continuation. With the
EHM-improved kernel they lie 14--16\% below $\rho_3(1690)$, $K_3^*(1780)$ and $\phi_3(1850)$, the same
offset as for the stretched $^3P_2$ states; in RL only the $\ssb$ state can be determined reliably, about 6\% below
$\phi_3(1850)$.

For the $3^{+-}$ and $3^{++}$ channels, $^1F_3$ and $^3F_3$ in the quark model, we cannot
extract reliable masses. The RL $\ssb$ branches point to masses near the $3^{--}$, as reported
for the MT interaction \cite{Fischer:2014xha,Hagel:2025ngi}, but the required extrapolations
go beyond the distances covered by our closure tests. With the EHM-improved kernel the $3^{+\pm}$
eigenvalues remain small and nearly flat over the accessible interval, so for these channels we
compare eigenvalue curves at fixed $M$ (Sect.~\ref{sec:chiral}).

\subsection{Spin dependence and the pairing of eigenvalue curves}
\label{sec:chiral}

\begin{figure*}[tp]
\centering
\figorplaceholder[\textwidth]{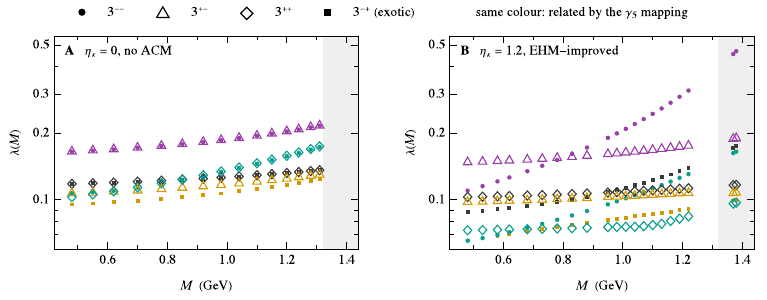}{$J=3$ chiral quartet without and with the ACM.}
\caption{The two largest eigenvalues of the $\ssb$ $3^{--}$ (filled circles), $3^{+-}$ (open triangles),
$3^{++}$ (open diamonds) and exotic $3^{-+}$ (filled squares) channels, without the ACM (panel~A:
$\eta_\kappa=0$, $D=1.04\GeV^2$) and with the EHM-improved kernel (panel~B: $\eta_\kappa=1.2$), at the same $\omega=0.8\GeV$ and
$M_s(0)=0.544\GeV$. Symbols of the same colour are branches related by the $\gamma_5$ mapping
(see text); the $\lambda$ axis is logarithmic. For the domains specified in \appref{app:numerics}, the directly accessible
interval common to both panels is $M<1.32\GeV$ (unshaded).}
\label{fig:quartet}
\end{figure*}

The near degeneracies in RL, of the $2^{-+}$ with the $2^{++}$ and of the $3^{+\pm}$ with the $3^{--}$,
have a simple origin. If the scalar part $B_f$ of the dressed-quark propagator vanished,
$S_f(p)=-i\gamma\cdot p\,\sigma_V^f(p^2)$ would anticommute with $\gamma_5$, and the RL kernel, built from
$\gamma_\mu\otimes\gamma_\nu$, would map a solution $\Gamma$ of the BSE onto the solutions $\gamma_5\Gamma$
and $\Gamma\gamma_5$ with the same eigenvalue. Equivalently, the BSE decouples into sectors in which the
covariants contain an even or an odd number of $\gamma$ matrices, and $\gamma_5$ maps a state $J^{PC}$ of
the even (odd) sector onto a state $J^{-P,C}$ ($J^{-P,-C}$); we have verified the corresponding relation
between the charge-conjugation signs of our $J=2$ and $J=3$ covariant bases. The channels $3^{--}$,
$3^{+-}$, $3^{++}$ and $3^{-+}$ thus share their eigenvalues pairwise---$(3^{--},3^{+-})$ and
$(3^{-+},3^{++})$ in the even sector, $(3^{--},3^{++})$ and $(3^{-+},3^{+-})$ in the odd one---and
analogously for $J=2$. In RL the propagator term $B_f(p^2)$ spoils this mapping. Its decrease
with momentum (Fig.~\ref{fig:massfunction}) makes small splittings plausible for states with little support at low relative
momentum. This eigenvalue pairing concerns the Dirac amplitudes at fixed flavour. Identifying
physical resonances as chiral partners also requires their flavour transformation properties.
In particular, for the appropriate two-flavour interpolators the $\pi_2$--$a_2$ pairing
involves $U(1)_A$; it is distinct from a pairing within an irreducible
$SU(2)_L\times SU(2)_R$ multiplet \cite{Glozman:2002kq,Glozman:2007ek}. We therefore use
the measured $\pi_2$--$a_2$ difference as an opposite-parity mass splitting. A small RL
eigenvalue splitting at $J=2$ or 3 alone does not establish effective chiral restoration in
the physical spectrum \cite{Glozman:2007ek,Pak:2013uba,Alkofer:2026vux}.

Figure~\ref{fig:quartet} compares the two leading eigenvalues of each $\ssb$ channel at fixed
$M$. In the matched no-ACM calculation (panel~A), the leading curves related by the $\gamma_5$ mapping
nearly coincide. Adding the ACM (panel~B) lifts these near-degeneracies. The tensor vertex structure
$\sigma_{\mu\nu}\ell_\nu$ commutes with $\gamma_5$ and hence transforms differently from
$\gamma_\mu$ under the amplitude mapping. It carries effects of DCSB into the kernel while
the vector and axial-vector Ward--Green--Takahashi identities used to construct the kernel
remain satisfied \cite{Chang:2010hb,Chang:2011ei}. Within the common directly accessible interval, the leading $3^{--}$ eigenvalue rises
more steeply with $M$ for the full kernel and exceeds the no-ACM curve above
$M\approx0.92\GeV$. The leading $3^{+-}$ and $3^{++}$ eigenvalues are reduced and remain well below unity. Consistently,
the 3PI kernel-first calculation places the $\ssb$ $3^{+-}$ near $2.6\GeV$, far above its RL value
\cite{Hagel:2026jen}. At fixed $M$ these trends indicate increased attraction in the stretched
$^3D_3$ channel relative to the positive-parity channels. They do not determine a shift in
the $3^{--}$ pole mass (\appref{app:continuation}).

The form of the interaction also affects the higher orbital channels: in RL, the broader QC
potential gives lower masses than the MT one for states with larger $J$ \cite{Hagel:2025ngi}. The large change in the $\pi_2$--$a_2$ splitting between RL and
the EHM-improved kernel therefore reflects the width as well as the ACM. The EHM-improved kernel removes
the near degeneracy but overshoots the empirical splitting by about $80\MeV$. In the $\ssb$ sector the
continued $3^{--}$ lies below the $2^{-+}$, whereas experimentally the $\phi_3(1850)$ lies slightly
above the $\eta_2(1870)$, if the latter is the $\ssb$ $2^{-+}$. Both discrepancies come from stretched
states that are too light and therefore constrain the strength and momentum dependence of the ACM.

%% ----------------------------------------------------------------------------
\section{Orbital angular momentum}
\label{sec:oam}

\subsection{Decomposition}

We decompose the Bethe--Salpeter wave function in a basis of covariants that are eigenfunctions of
the rest-frame orbital angular momentum $L^2$ \cite{Hilger:2015ora},
\begin{equation}
 \begin{aligned}
 \chi(k;P)&=\sum_i\mathcal{F}_i(k^2,k\cdot P)\,\mathcal{T}_i(k,P),\\
 L^2\mathcal{T}_i&=l_i(l_i+1)\mathcal{T}_i .
 \end{aligned}
\end{equation}
For axial-vector mesons the eight covariants carry $l_i=\{0,0,1,1,1,1,2,2\}$ and for scalar mesons the four
covariants carry $l_i=\{0,1,0,1\}$. Both sets are related to the bases used to solve the BSE by linear
transformations. The normalisation of the wave function can then be written as a sum of contributions
$N^{ij}$ bilinear in $\mathcal{F}_i$ and $\mathcal{F}_j$. Grouping them according to $(l_i,l_j)$
defines signed sector contributions $S$, $S$--$P$, $P$, $P$--$D$, $D$, $S$--$D$, which add up to
100\% \cite{Xiao:2025cqz}. Because interference terms can be large and of either sign, we also
quote squared weights,
\begin{equation}
 w_{ll'}=\frac{\sum_{(i,j)\in(l,l')}|N^{ij}|^2}{\sum_{i,j}|N^{ij}|^2},
 \label{eq:weights}
\end{equation}
in analogy with the scheme of Ref.~\cite{Hilger:2015ora}. These weights are diagnostics of the
covariant wave function and not probabilities.

Two normalisations are available \cite{Xiao:2025cqz}: the canonical one, which involves the
derivative of the propagators \emph{and of the kernel} with respect to $P$, and a Nakanishi-type
one \cite{Nakanishi:1965zza}, in which the $P$ dependence enters only through an overall factor
$\mathrm{d}\lambda/\mathrm{d}P^2$ that cancels in the fractions. Both yield the same normalised amplitude,
but they partition different integrands, so the fractions differ between them (\appref{app:oamvalidation}).
Norm contributions of the Nakanishi type are also used to quantify the internal structure of
four-quark states \cite{Hoffer:2024alv}.
Because the EHM-improved kernel depends on
$P$ through the auxiliary functions, we use the Nakanishi-type decomposition [Eq.~(14) of
Ref.~\cite{Xiao:2025cqz}] to compare the two kernels. For RL, where the kernel is $P$ independent, the
canonical decomposition [Eq.~(12) of Ref.~\cite{Xiao:2025cqz}] is complete and serves as a test of
the implementation: our RL results agree with those of Refs.~\cite{Xiao:2025cqz,Hilger:2015ora} within
two percentage points (see \appref{app:oamvalidation}), which also indicates that the on-shell weights depend little on the form of the
RL interaction.

\subsection{Results}

\begin{figure*}[tp]
\centering
\figorplaceholder[\textwidth]{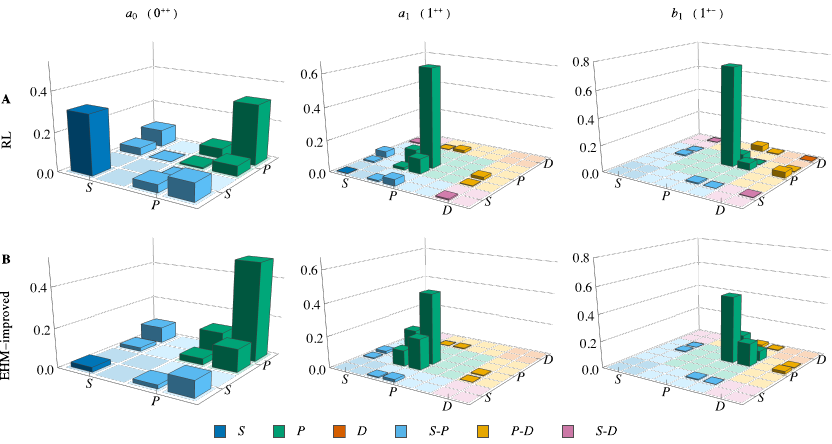}{Element-wise squared OAM contributions of the $\uu$ $a_0$,
$a_1$ and $b_1$ for RL and EHM-improved.}
\caption{Squared Nakanishi-type contributions $|N^{ab}|^2/\sum_{a,b}|N^{ab}|^2$ of the pairs $(a,b)$ of
covariants of the $L^2$ eigenbasis for the $\uu$ $a_0$, $a_1$ and $b_1$ at their pole masses, in RL (row~A) and EHM-improved (row~B). Covariants are ordered by $l$; colours denote the $(l_a,l_b)$ sector, and the base tiles mark the
sector of each pair. The two panels of each column share the vertical scale.}
\label{fig:oammatrix}
\end{figure*}

The axial-vector states are already $P$-wave dominated in RL, and the EHM-improved kernel makes them
more so. In the rest-frame Nakanishi-type decomposition (Table~\ref{tab:oam}) the squared $P$-wave
weights of all four equal-flavour axial-vector states rise above 90\%, with little difference between light and
strange quarks, and the $P$--$D$ interference of the $b_1$ is roughly halved. In the matched no-ACM
calculation the $1^{+-}$ weights are close to those of RL, and the $1^{++}$ weights lie about halfway
between RL and the full kernel.

The scalar sector changes much more (Fig.~\ref{fig:oammatrix}). In RL the $\uu$ scalar core has
comparable $S$- and $P$-wave weights. With the EHM-improved kernel the $S$-wave weight nearly
disappears and the $P$ wave carries about three quarters of the squared normalisation; the $u\bar s$
and $\ssb$ cores follow the same trend. The improved scalar cores are thus predominantly $P$ wave, as
the quark model assumes, although with larger admixtures than the axial-vector states. The matched
calculation attributes this change to the ACM: without it the $\uu$ and $\ssb$ scalar cores keep
almost the RL weights, although the interaction width is that of the EHM-improved kernel.

The signed contributions show why these percentages must be read with care. For the EHM-improved $\uu$
scalar the diagonal $S$ and $P$ contributions each exceed 100\% and are largely cancelled by the
$S$--$P$ interference. The squared weights of Eq.~\eqref{eq:weights} compare the three calculations
in a common basis and normalisation; they are not partial-wave probabilities.

%% ----------------------------------------------------------------------------
\section{Summary and perspectives}
\label{sec:summary}

The dressed-quark ACM does not shift all $P$-wave mesons alike. Relative to a calculation without it,
matched in interaction width and infrared quark mass, it raises the $^3P_0$ most, then the $^3P_1$ and
$^1P_1$, and it adds attraction in the stretched $^3P_2$ channel. This is the pattern of a
spin--orbit interaction, although the proportions are not those of a pure $\mathbf{L}\cdot\mathbf{S}$
term. The splitting it introduces between the two axial-vector states is nearly flavour independent
and places the $^3P_1$ above the $^1P_1$. Together with the change in interaction width, the ACM brings the
$a_1$--$\rho$ splitting close to experiment.

The ACM also reshapes the wave functions. In a rest-frame decomposition it turns the $\uu$ and $\ssb$
scalar cores from mixed $S$- and $P$-wave states into predominantly $P$-wave ones, whereas the matched calculation
without it keeps the RL composition. The axial-vector states, already $P$-wave dominated in RL,
change little.

The kernel also improves the orbitally excited states that are not stretched: the $^1D_2$
pseudotensors move to within a few per cent of experiment. Together with the first radial
excitations, which kernels of this type describe well in both mass and internal structure
\cite{Xu:2022kng,Xu:2025cyj}, this shows that the benefits extend beyond the ground states. The
stretched $^3P_2$ and $^3D_3$ states remain too light, consistent with the attraction the ACM adds in
these channels, and the $\pi_2$--$a_2$ splitting comes out too large; at $J=3$ the ACM also lifts the
approximate $\gamma_5$ pairings of the no-ACM eigenvalues. The flavour dependence shows a related
limitation: the $\ssb$--$\uu$ mass difference hardly depends on the channel, whereas experimentally it
decreases with orbital excitation, which accounts for most of the low $\phi$ mass. In the $u\bar s$
$1^+$ channel the mixing of the $^3P_1$ and $^1P_1$ configurations is too weak, so that the
$K_1(1400)$ comes out too light. A scan of
$\eta_\kappa$ with the same matching prescription could test whether the attraction in the stretched
channels can be reduced while the improvement elsewhere is kept.

Calculations with self-consistently dressed quark--gluon vertices approach these questions from the
opposite direction. There the vertex, with all its tensor structures, is obtained from its
Dyson--Schwinger equation, and the Bethe--Salpeter kernel follows from the same truncation, so that
no vertex ansatz is needed \cite{Williams:2015cvx,Sanchis-Alepuz:2015qra,Ferreira:2026gbe}. Such calculations find a vector--axial-vector splitting in accord with experiment and radial
excitations much improved over RL \cite{Williams:2015cvx,Ferreira:2026gbe}, in line with the
EHM-improved results here and in Ref.~\cite{Xu:2022kng}. Exploratory kernel-first calculations based
on the 3PI effective action have recently been extended to $J=2$ and, for $\ssb$, to a few states with
$J=3$ and 4 \cite{Hagel:2026jen}. These calculations rely on extrapolation from spacelike momenta,
which limits their precision for the heavier states. The closed-form kernel used here makes a direct
survey up to $J=3$, a matched no-ACM comparison and
an orbital decomposition practicable, at the price of a model for the strength and momentum
dependence of the ACM. A self-consistent vertex would fix that model; conversely, the present results
single out the stretched $^3P_2$ and $^3D_3$ states and the $\pi_2$--$a_2$ splitting as the channels
most sensitive to it. At the next level, the 4PI effective action adds meson--meson channels to the
kernel and yields hadronic widths \cite{Wessely:2026cqq}; since its decay diagrams depend on the quark
propagators and pseudoscalar amplitudes, beyond-RL inputs such as the present ones would make the
broad $P$- and $D$-wave states studied here natural applications.

The same approach can be extended to mesons with one heavy quark. In the heavy-quark limit the
$P$-wave $D$ and $D_s$ mesons form two doublets, $j^P=\tfrac12^+$ ($0^+$, $1^+$) and $\tfrac32^+$
($1^+$, $2^+$), where $j$ is the total angular momentum of the light degrees of freedom. The splitting
between the doublets is then determined by the light degrees of freedom, whereas the splitting within
each doublet vanishes in that limit. These mesons would therefore show how the spin--orbit effects
found here act when only one quark is light. Open-flavour mesons have been studied in RL
\cite{Hilger:2017jti,Xu:2024rew}, with a dressed quark--gluon vertex for pseudoscalar and vector ground states
\cite{Gomez-Rocha:2015qga}, and with a contact interaction in which the
spin--orbit repulsion in the positive-parity channels is represented by a phenomenological parameter
\cite{Yin:2021uom}. Like the light scalars (Sect.~\ref{sec:scalar}), the $\tfrac12^+$ $c\bar s$
states $D_{s0}^*(2317)$ and $D_{s1}(2460)$ lie below the $DK$ and $D^*K$ thresholds and well below
quark-model expectations \cite{Godfrey:1985xj}, and have been interpreted as states with large
$D^{(*)}K$ components \cite{Guo:2017jvc,Mohler:2013rwa}. Comparing their computed cores with the conventional $\tfrac32^+$
doublet, $D_{s1}(2536)$ and $D_{s2}^*(2573)$, would show how much of their low masses must come from
this coupling, which the 4PI framework could then include \cite{Wessely:2026cqq}. Exotic candidates
such as the $T_{cc}^+(3875)$ \cite{LHCb:2021vvq,LHCb:2021auc} require four-quark or meson--meson
equations.

\begin{acknowledgements}
The author thanks Zhao-Qian Yao for valuable discussions and for important contributions to the
method used to continue the eigenvalue curves, and Markus Q. Huber for fruitful discussions on related
work. This work was supported by the Spanish Ministry of Science and Innovation (MICINN) under
Grant No.~PID2022-140440NB-C22. The author is also grateful to Jos\'e Rodr\'{\i}guez-Quintero and Craig D. Roberts for
helpful discussions.
\end{acknowledgements}

\section*{Declarations}

\paragraph{Data Availability Statement.}
Data will be made available on reasonable request. [Author's comment: The masses, decay
constants, mass differences and orbital decompositions discussed in this work are listed in
Tables~\ref{tab:psv}--\ref{tab:oam}. The underlying eigenvalue curves, propagator solutions
and fit windows are available from the author on reasonable request.]

\paragraph{Code Availability Statement.}
Code/software will be made available on reasonable request. [Author's comment: The
code/software generated and/or analysed during the current study is available from the
author on reasonable request.]

\paragraph{Competing interests.}
The author has no competing interests to declare that are relevant to the content of this
article.

\paragraph{Use of AI tools.}
AI tools were used to polish the English and to check the consistency of numerical values reported in the text and tables.

%% ----------------------------------------------------------------------------
\appendix

\section{Numerical details and continuation of the eigenvalue curve}
\label{app:numerics}
\label{app:continuation}

\paragraph{Complex domain.}
{Since our framework is formulated in Euclidean space, for $P=(\vec 0,iM)$ the propagator arguments $q_\pm^2$ sample parabolic regions of the complex plane.} The propagators are computed on parabolas with apex $-\Delta_f^2$; with the momentum
partition $\eta=\Delta_f/(\Delta_f+\Delta_g)$ the BSE can be solved directly for
$M<\Delta_f+\Delta_g$. The admissible $\Delta_f$ is limited by the complex-conjugate singularities of
the dressed-quark propagator; the results are insensitive to the choice of $\Delta_f$ within this limit.
Without the ACM these singularities lie closer to the real axis, and the control calculation uses
$\Delta_u=0.55\GeV$ and $\Delta_s=0.66\GeV$.

% Numerical rows as in figs/oam_tables.tex; regenerate from the runs if the inputs change.
\begin{table*}[t]
\centering\footnotesize
\caption{Rest-frame orbital decomposition of scalar and axial-vector mesons (per cent).
For each state we give the signed contributions to the Nakanishi-type normalisation
[Eq.~(14) of Ref.~\cite{Xiao:2025cqz}] and the squared weights of Eq.~\eqref{eq:weights}.
The latter are formed before grouping by $(l,l')$ and are not probabilities. The
canonical expression used for the RL check is Eq.~(12) of Ref.~\cite{Xiao:2025cqz}.
Masses $M$ are in GeV. For the EHM-improved $\ssb$ scalar the weights are interpolated
between $M=1.33$ and $1.37\GeV$. Standard RL uses the QC interaction of Ref.~\cite{Qin:2011dd}. The no-ACM control is the matched calculation of Table~\ref{tab:control}, evaluated at its own masses.}
\label{tab:oam}
\setlength{\tabcolsep}{3.5pt}
\begin{tabular}{@{}l@{\hspace{1.2em}}r@{\hspace{1em}}l*{6}{@{\hspace{1em}}r}@{}}
\toprule
State & $M$ & & $S$ & $S$--$P$ & $P$ & $P$--$D$ & $D$ & $S$--$D$ \\
\midrule
\multicolumn{9}{@{}l}{\emph{RL}} \\
$a_0$ ($\uu$, $0^{++}$) & 0.646 & signed & $112.82$ & $-47.74$ & $34.93$ & --- & --- & --- \\
 &  & squared & $30.63$ & $26.65$ & $42.72$ & --- & --- & --- \\
$K_0^*$ ($u\bar s$, $0^+$) & 0.874 & signed & $113.71$ & $-59.45$ & $45.74$ & --- & --- & --- \\
 &  & squared & $18.82$ & $31.93$ & $49.26$ & --- & --- & --- \\
$f_0$ ($\ssb$, $0^{++}$) & 1.065 & signed & $113.53$ & $-71.15$ & $57.62$ & --- & --- & --- \\
 &  & squared & $9.14$ & $27.58$ & $63.29$ & --- & --- & --- \\
$a_1$ ($\uu$, $1^{++}$) & 0.885 & signed & $33.12$ & $-110.25$ & $161.12$ & $-76.42$ & $-5.92$ & $98.36$ \\
 &  & squared & $0.39$ & $10.21$ & $83.11$ & $4.62$ & $0.01$ & $1.67$ \\
$b_1$ ($\uu$, $1^{+-}$) & 0.806 & signed & $-4.00$ & $-40.47$ & $161.72$ & $-85.47$ & $19.06$ & $49.16$ \\
 &  & squared & $0.01$ & $2.47$ & $85.61$ & $10.61$ & $0.33$ & $0.97$ \\
$f'_1$ ($\ssb$, $1^{++}$) & 1.242 & signed & $30.38$ & $-103.87$ & $154.36$ & $-64.32$ & $-6.58$ & $90.02$ \\
 &  & squared & $0.20$ & $9.07$ & $86.46$ & $3.42$ & $0.01$ & $0.84$ \\
$h'_1$ ($\ssb$, $1^{+-}$) & 1.150 & signed & $-4.87$ & $-40.48$ & $161.19$ & $-84.48$ & $17.44$ & $51.20$ \\
 &  & squared & $0.01$ & $2.18$ & $87.92$ & $9.20$ & $0.15$ & $0.54$ \\
\midrule
\multicolumn{9}{@{}l}{\emph{No-ACM control}} \\
$a_0$ ($\uu$, $0^{++}$) & 0.666 & signed & $118.00$ & $-47.44$ & $29.44$ & --- & --- & --- \\
 &  & squared & $29.73$ & $23.59$ & $46.68$ & --- & --- & --- \\
$f_0$ ($\ssb$, $0^{++}$) & 0.961 & signed & $133.18$ & $-91.51$ & $58.33$ & --- & --- & --- \\
 &  & squared & $8.52$ & $22.09$ & $69.38$ & --- & --- & --- \\
$a_1$ ($\uu$, $1^{++}$) & 1.042 & signed & $52.87$ & $-189.92$ & $241.98$ & $-156.67$ & $-1.42$ & $153.16$ \\
 &  & squared & $0.19$ & $7.29$ & $87.44$ & $4.25$ & $0.00$ & $0.83$ \\
$b_1$ ($\uu$, $1^{+-}$) & 1.055 & signed & $-2.29$ & $-95.94$ & $252.27$ & $-209.49$ & $54.62$ & $100.84$ \\
 &  & squared & $0.00$ & $2.56$ & $84.74$ & $11.63$ & $0.41$ & $0.66$ \\
$f'_1$ ($\ssb$, $1^{++}$) & 1.257 & signed & $59.70$ & $-215.85$ & $258.54$ & $-162.61$ & $-0.69$ & $160.90$ \\
 &  & squared & $0.13$ & $6.48$ & $89.54$ & $3.35$ & $0.00$ & $0.50$ \\
$h'_1$ ($\ssb$, $1^{+-}$) & 1.269 & signed & $-1.99$ & $-112.93$ & $277.38$ & $-244.26$ & $63.81$ & $117.98$ \\
 &  & squared & $0.00$ & $2.20$ & $87.20$ & $9.91$ & $0.27$ & $0.42$ \\
\midrule
\multicolumn{9}{@{}l}{\emph{EHM-improved}} \\
$a_0$ ($\uu$, $0^{++}$) & 1.184 & signed & $256.98$ & $-491.24$ & $334.25$ & --- & --- & --- \\
 &  & squared & $2.48$ & $20.85$ & $76.67$ & --- & --- & --- \\
$K_0^*$ ($u\bar s$, $0^+$) & 1.133 & signed & $169.76$ & $-238.46$ & $168.70$ & --- & --- & --- \\
 &  & squared & $5.56$ & $25.57$ & $68.88$ & --- & --- & --- \\
$f_0$ ($\ssb$, $0^{++}$) & 1.341 & signed & $245.90$ & $-456.25$ & $310.35$ & --- & --- & --- \\
 &  & squared & $1.75$ & $18.59$ & $79.66$ & --- & --- & --- \\
$a_1$ ($\uu$, $1^{++}$) & 1.197 & signed & $118.89$ & $-458.27$ & $447.91$ & $-290.93$ & $5.33$ & $277.08$ \\
 &  & squared & $0.07$ & $4.72$ & $93.32$ & $1.72$ & $0.00$ & $0.17$ \\
$b_1$ ($\uu$, $1^{+-}$) & 1.167 & signed & $-10.12$ & $-234.26$ & $451.51$ & $-378.25$ & $81.24$ & $189.89$ \\
 &  & squared & $0.00$ & $2.09$ & $92.15$ & $5.50$ & $0.08$ & $0.18$ \\
$f'_1$ ($\ssb$, $1^{++}$) & 1.374 & signed & $97.66$ & $-381.97$ & $384.44$ & $-240.34$ & $1.16$ & $239.06$ \\
 &  & squared & $0.07$ & $4.88$ & $93.11$ & $1.76$ & $0.00$ & $0.17$ \\
$h'_1$ ($\ssb$, $1^{+-}$) & 1.342 & signed & $-8.43$ & $-190.28$ & $400.00$ & $-342.19$ & $73.79$ & $167.12$ \\
 &  & squared & $0.00$ & $1.83$ & $92.24$ & $5.69$ & $0.08$ & $0.16$ \\
\bottomrule
\end{tabular}
\end{table*}

\paragraph{Charge-conjugation fingerprints.}
For equal-mass systems, charge-conjugation symmetry requires each amplitude $F_i(k^2,k\cdot P)$ in
$\Gamma=\sum_iF_i\tau_i$ to be even or odd in $z=k\cdot P/(\sqrt{k^2}\sqrt{P^2})$, according to the $C$ sign of the
covariant $\tau_i$. The $z$-parity of the Chebyshev moments of all $F_i$ thus assigns $C$ to each
eigenvector---separating, e.g., the $a_1$ ($1^{++}$) from the $b_1$ ($1^{+-}$)---and allows the iteration
to be projected onto definite $C$; points near avoided crossings, where the assignment is ambiguous, are
excluded. For $u\bar s$ systems branches are followed by continuity.

\paragraph{Auxiliary functions.}
The equations for the auxiliary functions are solved anew at each $M$, as in Ref.~\cite{Xu:2022kng}.
Their numerical solutions carry a small uncertainty that depends on $M$ but not on the BSE channel. For
directly computed states it changes the masses by at most a few MeV, but it matters for the very flat
eigenvalue curves of the pion and the kaon and for states obtained by continuation. The latter are
therefore computed from points whose solutions vary smoothly with $M$ and carry a second uncertainty of
$15\MeV$. Where the solution at a given $M$ is markedly less accurate we interpolate between
neighbouring points, which sets the uncertainty of the $\ssb$ scalar, and the normalisation derivative
$\mathrm{d}\lambda/\mathrm{d}P^2$ entering the decay constants is taken from the smooth eigenvalue curve.

\paragraph{Continuation.}
For states above the direct domain we compute $\lambda(M)$ on a grid inside the domain and
continue it to $\lambda=1$. The Schlessinger point method \cite{Schlessinger:1968vsk} proved unreliable at the required extrapolation distances: for the EHM-improved
$a_2$, nearly all rational approximants constructed from subsets of the data develop poles inside the data
interval. This behaviour is expected for rational approximants of functions with branch points
\cite{Stahl:1997}, here associated with the singularities of the dressed-quark propagators. We
therefore use a pole-free form, which we call form I,
\begin{equation}
 \lambda(M)=(\alpha_0+\alpha_1M+\alpha_2M^2+\alpha_3M^3)\,e^{\beta M^2},
 \label{eq:formI}
\end{equation}
motivated by the observation that $\mathrm{d}\ln\lambda/\mathrm{d}M^2$ varies little over the computed
range, so that the growth of $\lambda$ is dominated by a Gaussian-type factor while the polynomial accounts
for the residual curvature. We treat Eq.~\eqref{eq:formI} as an empirical form, applied in windows
well away from $M=0$, and tested two alternatives. Replacing its prefactor by a cubic polynomial in
$M^2$, with the same number of parameters, would reflect the dependence of $\lambda$ on $P^2=-M^2$; it
increases the residuals by a factor of two to five and fails the closure tests described below,
overshooting the direct $a_2$ mass by 16--100\,MeV for continuation distances of 0.30--0.36\,GeV. A
second form, $(\alpha_0+\alpha_2M^2+\alpha_3M^3)\,e^{\beta M^4}$ (form II), passes the closure tests. For
all continued RL states and for the $J=3$ states, including the RL $\ssb$ $3^{--}$ continued over
$0.36\GeV$, both alternatives agree with form I within $11\MeV$. They differ for the EHM-improved $^1D_2$
states: the $M^2$ polynomial gives masses higher by 27--37\,MeV, in line with its overshoot in the
closure tests, and form II by 0.1--0.17\,GeV. Form II, however, describes these eigenvalue curves with
residuals in $\lambda$ of 1--9$\times10^{-4}$, compared with at most $4\times10^{-5}$ for form I. We
therefore use form I.

Closure tests on two directly accessible states, the $a_2$ and the $a_1$, show that truncating the data
and extrapolating over up to about $0.3\GeV$ reproduces the direct masses within $5\MeV$, provided the fit
window does not include an avoided crossing. We use $\pm5\MeV$ as a continuation systematic for smooth branches on the basis of these
tests. For distances beyond the tested range this is an extrapolation of the error estimate,
not a bound validated at the longer distance. The largest continuation distance in
Table~\ref{tab:masses} is about $0.4\GeV$. For the no-ACM $\ssb$ control, whose direct limit is
$2\Delta_s=1.32\GeV$, the leading $3^{--}$ eigenvalue is only 0.22 at $M=1.31\GeV$ and rises
slowly; the same holds for the no-ACM $2^{++}$ eigenvalues, 0.42 for $\uu$ at $M=1.09\GeV$ and
0.47 for $\ssb$ at $M=1.31\GeV$. Any pole would lie far beyond the range of the closure tests.
Sections~\ref{sec:tensor} and \ref{sec:chiral} therefore compare eigenvalues in the common direct
domain and assign no numerical $2^{++}$ or $3^{--}$ pole shift to the ACM.

With form I, the result depends on the lower edge $M_{\rm lo}$ of the fit window: windows restricted to
higher masses describe the steepening of $\lambda(M)$ near the edge of the domain better but have a shorter
lever arm. We therefore scan $M_{\rm lo}$ over all usable points with $M_{\rm top}-M_{\rm lo}\ge0.29\GeV$,
where $M_{\rm top}$ is the highest usable point, and quote the midpoint of the results as central value and
half of their spread, combined in quadrature with the continuation systematic, as uncertainty. Only points
whose auxiliary-function solutions vary smoothly with $M$ are used. States for which the window scan does not
converge or the lever-arm condition cannot be met are not quoted: the $2^{--}$ states, whose eigenvalue
curves pass through exceptional points; the upper EHM-improved $u\bar s$ $2^-$, which has an avoided crossing
near the edge of the domain; the RL $\uu$ and $u\bar s$ $3^{--}$; and the EHM-improved $3^{+\pm}$ states.

\section{Complete orbital decompositions and normalisation dependence}
\label{app:oamvalidation}

Table~\ref{tab:oam} lists the signed contributions and the squared weights of all scalar and
axial-vector states discussed in Sect.~\ref{sec:oam}.

For RL, where the kernel does not depend on $P$, the canonical decomposition [Eq.~(12) of
Ref.~\cite{Xiao:2025cqz}] can also be evaluated. As stressed in Ref.~\cite{Xiao:2025cqz}, an OAM
decomposition depends on the frame and on the normalisation integrand used to define it, and the
signed contributions indeed differ markedly between the two normalisations: for the $\uu$ $b_1$,
for example, the $P$-wave contribution is 162\% with the Nakanishi-type normalisation and $-38\%$
with the canonical one. The squared weights are less sensitive. They differ by 13--16 percentage
points for the scalar states (42.7\% and 58.6\% for the $\uu$ $a_0$) and by at most 5 points for the
axial-vector states. With the canonical normalisation, the squared $P$-wave weights of the $\uu$
$a_0$, $a_1$ and $b_1$, 58.6\%, 87.1\% and 82.3\%, agree within two percentage points with those of
Ref.~\cite{Hilger:2015ora} (58.8\%, 85.6\% and 80.5\%), obtained with a different RL interaction.
For these reasons Sect.~\ref{sec:oam} compares the two kernels through squared weights within a
single normalisation.

\paperbibliography{refs}

\end{document}